\documentclass[11pt]{article}
\usepackage[margin=1in]{geometry}
\usepackage[utf8]{inputenc}
\usepackage{caption}
\usepackage{amsmath}
\usepackage{amsfonts}
\usepackage{amssymb}
\usepackage{amsthm}

\usepackage{algorithm}
\usepackage{algpseudocode}
\usepackage{tikz}
\usetikzlibrary{shapes.geometric, positioning}
\usepackage{quantikz}
\usepackage{subcaption}
\usepackage{pgfplots}
\pgfplotsset{compat=1.18}
\usepackage[colorlinks=true, citecolor=blue, linkcolor=blue, urlcolor=blue]{hyperref}
\usepackage[
    backend=biber,
    style=authoryear,
    maxcitenames=1,
    mincitenames=1
]{biblatex}
\newtheorem{proposition}{Proposition}

\usepackage{graphicx}

\begin{document}
\pagestyle{empty}
\begin{center}
{\Large\bf Decomposition for Binary Quadratic Problems: Combining Exact and Quantum Methods  }\\[10pt]
\begin{tabular}{ccc}
Baptiste Deshayes$^1$ & Silvia Di Gregorio$^1$ &  Lucas Létocart $^1$\\
deshayes@lipn.univ-paris13.fr & digregorio@lipn.univ-paris13.fr & letocart@lipn.univ-paris13.fr
\end{tabular}\\[10pt]
$^1$Laboratoire d'Informatique de Paris Nord (LIPN), Université Sorbonne Paris Nord
\end{center}

\rule[1ex]{\textwidth}{.2pt} 
{\bf Abstract:} Binary Quadratic Problems (BQP) are a class of combinatorial optimization problems that involve minimizing or maximizing a quadratic objective function with binary variables. BQP are often constrained by additional equalities and inequalities (quadratic or linear). These problems have applications in various fields, including finance, engineering, and computer science. However, solving BQP problems can be computationally challenging due to their NP-hard nature. In this paper, we propose a decomposition method for BQP problems that combines the strengths of both exact and quantum methods. 
In addition, to avoid the actual limitation of quantum algorithms, we propose a subgraphs decomposition for Max Cut problems that allows to divide the original problem in several subproblems.
\rule[1ex]{\textwidth}{.2pt}

%%%%%%%%%%%%%%%%%%%%%%%%%%%%%%%%%%%%%%%%%%%%%%%%%%%%%%%%%%%%%%%%%%%%%%

% Text of your paper here
\section{Introduction}

Let us consider Binary Quadratic Problems (BQP), whose general formulation is:
\begin{equation}
\begin{aligned}
\max \quad & x^\top Q x \\
\text{s.t.} \quad & x^\top A_i x \leq b_i \quad && \forall i \in \mathcal{I} \\
& x \in \{0,1\}^n
\end{aligned}
\label{eq:BQP}\hspace{3mm},
\end{equation}
where  $n$ is the number of binary variables, $\mathcal{I}$ is the finite set of indices of the constraints, $Q, A_i \in \mathbb{R}^{n \times n}$ are symmetric matrices, $b_i \in \mathbb{R}$ for all $i \in \mathcal{I}$. BQP consist in optimizing a quadratic function over binary variables, possibly subject to additional quadratic constraints or linear constraints arising from diagonal terms of the constraint matrices. They arise in many applications of combinatorial optimization, including graph partitioning, assignment, scheduling, and network design (\cite{korte_combinatorial_2018,loiola_survey_2007, kellerer_optimizing_2016, magnanti_network_1984}). They are generally difficult to solve exactly as the number of variables increases (\cite{0-1programming,DWR_for_BQP}).

Quantum computing has recently been investigated as an approach for solving combinatorial optimization problems. In particular, Quantum Approximate Optimization Algorithms, Quantum Annealing, and Grover-based methods have been applied to binary optimization problems (\cite{farhi_quantum_2014,Das2008,gilliam_grover_2021}). However, current quantum hardware remains limited in terms of the number of usable qubits, noise, connectivity, and circuit depth (\cite{quantum_challenge}). This makes it impossible to directly solve large-scale optimization problems on quantum devices and justifies the use of hybrid quantum-classical approaches.

Decomposition methods provide a natural framework for combining such approaches. For example in a Dantzig--Wolfe reformulation (\cite{ColumnGeneration}), the problem is separated into a restricted master problem and pricing problems, where the latters are used to generate improving columns. Such reformulations have been studied for binary quadratic problems (\cite{Dantzig1963}), and matrix generation methods have been proposed for binary quadratically constrained quadratic problems (\cite{bettiol_mining}). More recently, \cite{da_silva_coelho_quantum_2023} proposed a quantum pricing-based column-generation framework in which quantum computing is used to solve the pricing problems. This approach provides a natural way of incorporating quantum optimization into a classical decomposition algorithm.

Nevertheless, the pricing problems themselves can remain too large for current quantum hardware. This limitation becomes particularly relevant when the original problem involves hundreds or even thousands of binary variables: although the decomposition reduces the problem size, the resulting pricing problems may still exceed the number of qubits available on current devices. This raises the question of how the structure of the original problem can be further exploited to construct quantum-compatible pricing problems without losing the benefits of the matrix-generation framework, which will be explained later in Sec.~\ref{Sec:Hybrid_Matrix_Generation}.

In the second part, we address qubit limitation by focusing on Quadratic Unconstrained Binary Optimization problems, and in particular on the Max Cut problem. Max Cut (\cite{Newman2016,Goemans_Williamson}) is a fundamental graph optimization problem that admits a natural quadratic binary formulation. It is also a standard benchmark for quantum optimization methods (\cite{farhi_quantum_2014}). We propose a graph-based decomposition that partitions a large Max Cut instance into smaller subproblems whose sizes can be controlled according to the capabilities of the quantum device. The resulting subproblems are integrated into a matrix generation procedure, allowing quantum algorithms to be used for pricing while avoiding the need to solve a single large quantum optimization problem.

The contribution of this work is therefore a hybrid decomposition framework combining classical matrix generation with quantum algorithm for solving the pricing subproblems in Sec.~\ref{Sec:Hybrid_Matrix_Generation}. 
Moreover Sec.~\ref{Sec:Max-Cut_Decomposition} deals with a new graph partitioning method to alleviate the hardware-size limitation of quantum pricing by distributing the pricing computation over several smaller, quantum-compatible subproblems while retaining information about their interactions through the decomposition.

\section{Literature Review}

Our work is rooted in the literature of combinatorial optimization (particularly in the context of quadratic binary optimization) and quantum computing. In this section, we provide a comprehensive review of the relevant literature. %that informs our research.

%%%%%%%%%%%%%%%%%%%%%%%%%%%%%%%%%%%%%%%%%%%%%%%%%%%%%%%%%%%%%%%%%%%%%%%%%%%%%%%%%%

%%%%%%%%%%%%%%%%%%%%%

                    % Quantum Algorithms for QUBO Problems

%%%%%%%%%%%%%%%%%%%%%

%%%%%%%%%%%%%%%%%%%%%%%%%%%%%%%%%%%%%%%%%%%%%%%%%%%%%%%%%%%%%%%%%%%%%%%%%%%%%%%%%%

\subsection{Quantum Algorithms for Quadratic Unconstrained Binary Optimization Problems}
\label{Sec:quantum_for_qubo}
The binary nature of Quadratic Unconstrained Binary Optimization (QUBO) problems makes them a natural candidate for quantum computing, as binary variables can be directly encoded into qubits. Several quantum algorithms have been investigated for solving QUBOs, including Quantum Annealing (QA), the Quantum Approximate Optimization Algorithm (QAOA), and Grover's Adaptive Search (GAS). We will briefly describe them in the following subsections.

\subsubsection{Quantum Annealing}

\begin{figure}[ht]
    \centering

    % =========================================================
    % Étape 1
    % =========================================================
    \begin{subfigure}{0.31\textwidth}
        \centering
        \begin{tikzpicture}
            \begin{axis}[
                width=\linewidth,
                height=5.2cm,
                xmin=-2.3, xmax=2.3,
                ymin=-0.4, ymax=5.0,
                axis lines=left,
                xlabel={$x$},
                ylabel={$H(x)$},
                xtick=\empty,
                ytick=\empty,
                clip=false,
            ]

            % Fonction actuelle
            \addplot[
                very thick,
                blue,
                samples=200,
                domain=-2.3:2.3
            ] {fzero(x)};

            % Minimum global
            \addplot[
                only marks,
                mark=*,
                mark size=2.2pt,
                blue
            ] coordinates {(0,0.2)};

            % Annotation
            \node[
                anchor=south,
                font=\small
            ] at (axis cs:0,0.2) {$\min$};

        \end{axis}
        \end{tikzpicture}
    \end{subfigure}
    \hfill
    % =========================================================
    % Étape 2
    % =========================================================
    \begin{subfigure}{0.31\textwidth}
        \centering
        \begin{tikzpicture}
            \begin{axis}[
                width=\linewidth,
                height=5.2cm,
                xmin=-2.3, xmax=2.3,
                ymin=-0.4, ymax=5.0,
                axis lines=left,
                xlabel={$x$},
                ylabel={$H(x)$},
                xtick=\empty,
                ytick=\empty,
                clip=false,
            ]

            % Ancienne courbe
            \addplot[
                very thick,
                gray!35,
                dashed,
                samples=200,
                domain=-2.3:2.3
            ] {fzero(x)};

            % Nouvelle courbe
            \addplot[
                very thick,
                blue,
                samples=200,
                domain=-2.3:2.3
            ] {fone(x)};

            % Minimum global courant
            \addplot[
                only marks,
                mark=*,
                mark size=2.2pt,
                blue
            ] coordinates {(0.62,0.48)};

        \end{axis}
        \end{tikzpicture}
    \end{subfigure}
    \hfill
    % =========================================================
    % Étape 3
    % =========================================================
    \begin{subfigure}{0.31\textwidth}
        \centering
        \begin{tikzpicture}
            \begin{axis}[
                width=\linewidth,
                height=5.2cm,
                xmin=-2.3, xmax=2.3,
                ymin=-0.4, ymax=5.0,
                axis lines=left,
                xlabel={$x$},
                ylabel={$H(x)$},
                xtick=\empty,
                ytick=\empty,
                clip=false,
            ]

            % Anciennes courbes
            \addplot[
                very thick,
                gray!25,
                dashed,
                samples=200,
                domain=-2.3:2.3
            ] {fzero(x)};

            \addplot[
                very thick,
                gray!45,
                dashed,
                samples=200,
                domain=-2.3:2.3
            ] {fone(x)};

            % Fonction finale
            \addplot[
                very thick,
                blue,
                samples=200,
                domain=-2.3:2.3
            ] {ftwo(x)};

            % Minimum global final
            \addplot[
                only marks,
                mark=*,
                mark size=2.2pt,
                blue
            ] coordinates {(0.3,0.55)};

        \end{axis}
        \end{tikzpicture}
    \end{subfigure}

    \caption{
       Evolution of the energy landscape during quantum annealing, with successive stages shown from left to right. 
    }
    \label{quantum_annealing}
\end{figure}
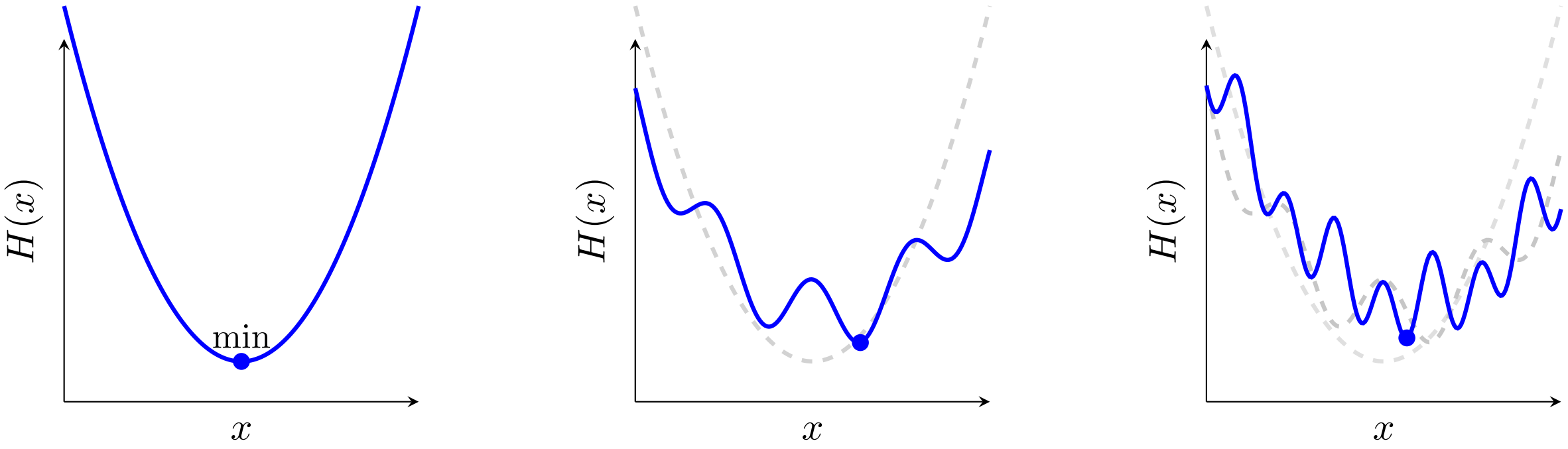

A way to solve QUBOs within a quantum framework is to use the Quantum Annealing (QA) approach (\cite{Das2008}). Indeed, a QUBO can be naturally encoded into an operator describing the energy of a quantum system, known as the Ising Hamiltonian (\cite{Lucas2014}). 
QA is a metaheuristic optimization algorithm that exploits quantum fluctuation to explore the solution space and seek low-energy solutions of a cost function. QA is based on the concept of adiabatic quantum computation and the adiabatic theorem (\cite{Born1928Beweis}). 
 The system is initially prepared in the ground state (i.e., the lowest-energy configuration corresponding to a global minimum) of a simple Hamiltonian whose ground state is easy to obtain. 
 The Hamiltonian is then progressively evolved towards a more complex one, namely the Ising Hamiltonian , encoding the QUBO that we aim to solve (\cite{Lucas2014}, see Fig.\ref{quantum_annealing}). Under ideal conditions, if this evolution is sufficiently slow, the adiabatic theorem ensures that the system remains close to its ground state throughout the process. At the end of the annealing process, measuring the ground state of the final Hamiltonian yields a solution corresponding to a minimum of the original QUBO problem.

 % ------------------------------------------------
% Fonctions correspondant aux trois étapes
% ------------------------------------------------

\pgfmathdeclarefunction{fzero}{1}{%
    \pgfmathparse{
        1*(#1)^2 + 0.2
        +0*sin(deg(2.5*#1))^2
        +0*sin(deg(5*#1))^2
    }%
}

% ============================================================
% Paysage intermédiaire
% ============================================================

\pgfmathdeclarefunction{fone}{1}{%
    \pgfmathparse{
       0.5*(#1-0.2)^2 + 0.4
        +1*cos(deg(2.5*#1))^2
        +0*sin(deg(5*#1))^2
    }%
}

% ============================================================
% Paysage final
% ============================================================

\pgfmathdeclarefunction{ftwo}{1}{%
    \pgfmathparse{
        0.5*(#1-1.4)^2 + (#1 - 0.6)
        +0.5*sin(deg(2.5*#1))^2
        +1*cos(deg(5*#1))^2
    }%
}

\subsubsection{Quantum Approximate Optimization Algorithm}

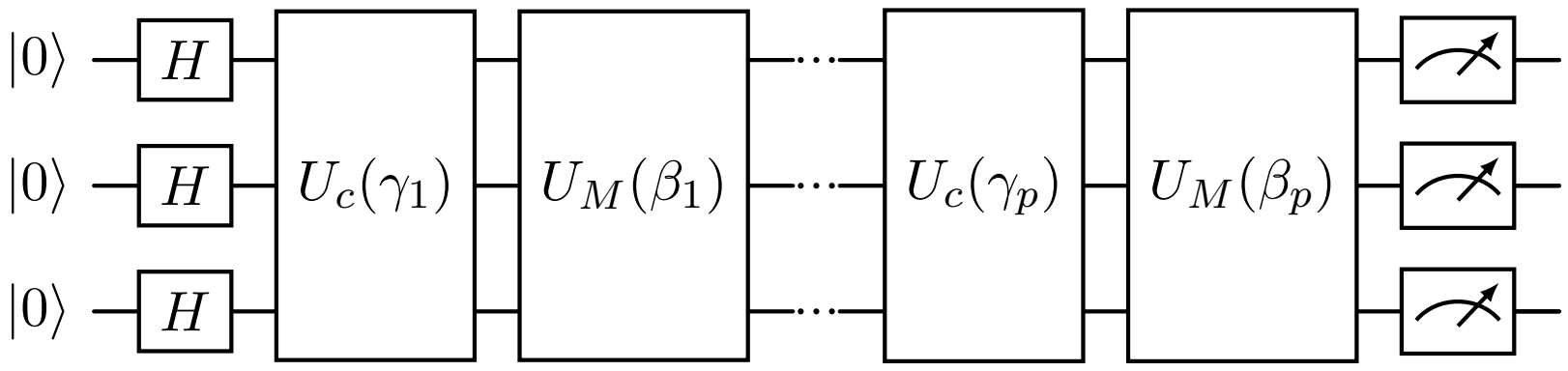
\begin{figure}[H]
\centering
\begin{quantikz}[column sep=0.8em, row sep=0.6em]
\lstick{$\ket{0}$} & \gate{H} & \gate[wires=3]{U_c(\gamma_1)} & \gate[wires=3]{U_M(\beta_1)} & ...& \gate[wires=3]{U_c(\gamma_p)} & \gate[wires=3]{U_M(\beta_p)} &\meter{} & \qw \\
\lstick{$\ket{0}$} & \gate{H} &                              &                              &...&                              &                              & \meter{} & \qw \\
\lstick{$\ket{0}$} & \gate{H} &                              &                              &...&                              &                              & \meter{} & \qw
\end{quantikz}
\caption{QAOA circuit for a 3-qubit system with $p$ layers. Each qubit is initialized in the state $\ket{0}$ and put into an equal superposition by a Hadamard gate $H$, representing an initial distribution over all possible bitstring solutions. At each layer, the cost unitary $U_c(\gamma_i)$ encodes the QUBO in a Hamiltonian, while the mixing unitary $U_M(\beta_i)$ drives the exploration of the solution space. The final measurements in the computational basis produce the bitstring solutions.}
\label{qaoa_circuit}
\end{figure}

One of the most promising quantum algorithms for combinatorial optimization is the Quantum Approximate Optimization Algorithm (QAOA), introduced by \cite{farhi_quantum_2014}. QAOA is a hybrid quantum-classical approach that combines quantum state evolution with classical parameter optimization and can be viewed as a discretized version of adiabatic quantum computation. Starting from an initial state, the algorithm alternates between two parameterized operators: a cost operator, which encodes the objective function of the optimization problem, and a mixer operator, whose role is to explore the solution space. More precisely, the corresponding cost and mixer operators are denoted respectively by $U_C(\gamma)$ and $U_M(\beta)$, where $\gamma$ and $\beta$ are variational parameters controlling the weight of the cost and mixing operation respectively. A QAOA circuit with depth $p$ consists of $p$ successive layers, each composed of a cost operator followed by a mixing operator, with parameters $\gamma=(\gamma_1,\ldots,\gamma_p)$ and $\beta=(\beta_1,\ldots,\beta_p)$. Fig.~\ref{qaoa_circuit} illustrates the structure of a QAOA circuit with $p$ such layers.

The QAOA procedure is iterative. For a given set of parameters $(\gamma,\beta)$, the quantum circuit is executed and the resulting quantum state is measured, producing computational basis states that correspond to binary solutions of the problem. The measurement outcomes can therefore be directly interpreted as candidate feasible solutions of the QUBO. The expectation value of the objective function is estimated from repeated measurements and provided to a classical optimizer, which updates the parameters in order to improve the expected objective value. The updated parameters are then used in another execution of the quantum circuit, and this quantum-classical optimization loop is repeated until a stopping criterion is reached.

At the end of the optimization, the most frequently measured or best observed computational basis state can be selected as the solution returned by QAOA. Increasing the number of layers $p$ provides a more expressive parameterized circuit and can lead to better approximations of the optimal solution, at the cost of increased circuit depth and a larger number of parameters to optimize.

The choice of the mixer operator $U_M$ in QAOA plays a role similar to neighborhood structures in classical optimization (i.e., defining which solutions can be explored from a given solution).
The standard mixer enables broad exploration of the search space and is well suited to unconstrained problems, while problem-specific mixers can be designed to restrict the evolution to feasible solutions when constraints must be preserved (\cite{hadfield} propose for example a mixer for preserved cardinality constraints). 
Overall, different mixers induce different exploration dynamics and can affect solution quality and convergence. 
The cost and mixer parameters are typically tuned via a classical optimization loop to increase the quality of the output quantum state.

\subsubsection{Grover's Adaptive Search}

For unstructured search problems, Grover's algorithm (\cite{grover_fast_1996}) offers a quadratic speedup over classical search algorithms. The main idea is to exploit quantum superposition to represent several candidate states simultaneously. However, a measurement returns only one of these states, with a probability given by the squared magnitude of its amplitude. Grover's algorithm therefore uses an oracle and an amplitude amplification procedure to increase the probability of measuring the desired state.

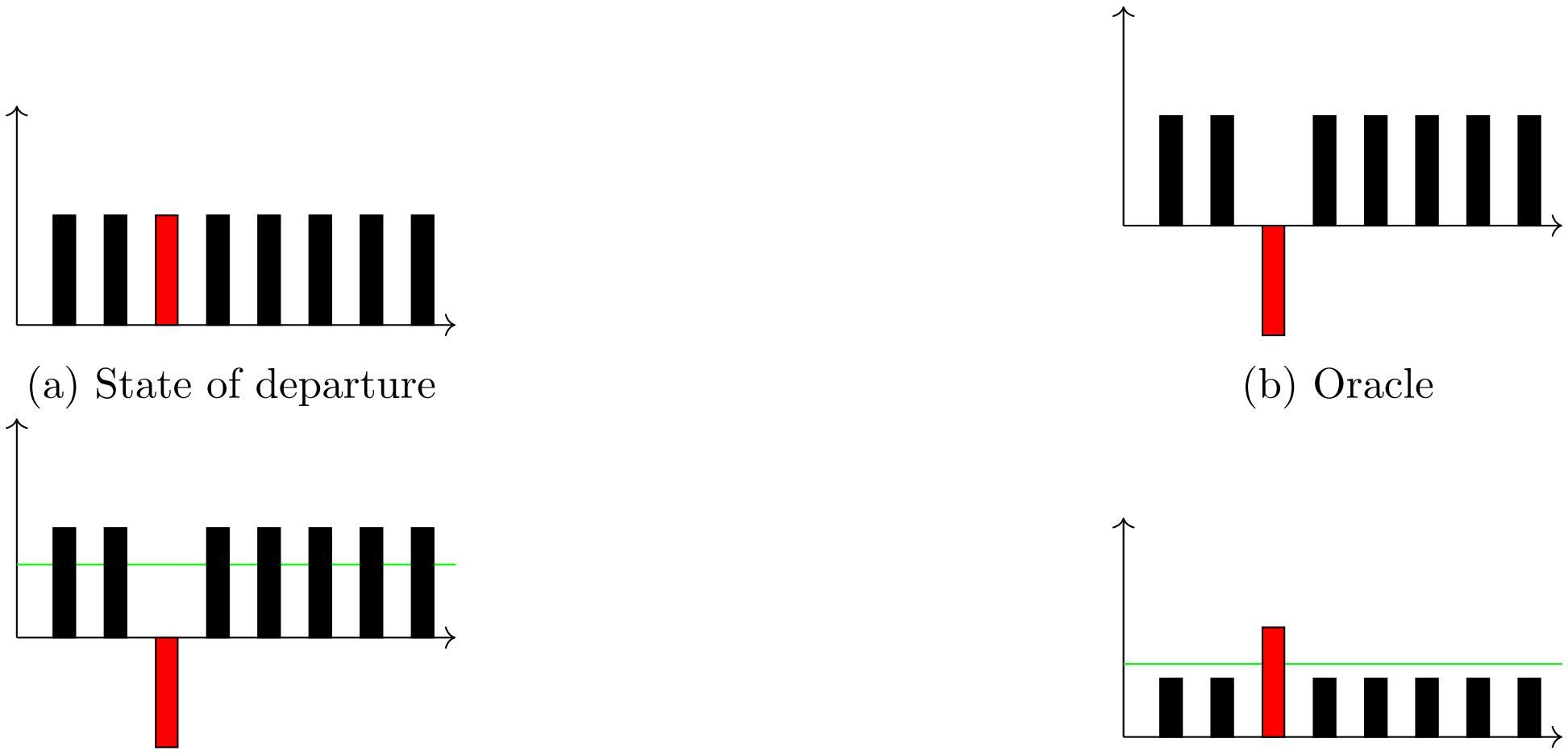
\begin{figure}[H]

\centering

% -------- Panel 1 --------
\begin{subfigure}{0.45\textwidth}
\centering
\begin{tikzpicture}[scale=0.6]
    % axes
    \draw[->] (0,0) -- (6,0);
    \draw[->] (0,0) -- (0,3);

    % bars
    \foreach \x in {0.5,1.2,2.6,3.3,4.0,4.7,5.4} {
        \draw[fill=black] (\x,0) rectangle ++(0.3,1.5);
    }

    % red bar
    \draw[fill=red] (1.9,0) rectangle ++(0.3,1.5);
\end{tikzpicture}
\caption{State of departure}
\end{subfigure}
\hfill
% -------- Panel 2 --------
\begin{subfigure}{0.45\textwidth}
\centering
\begin{tikzpicture}[scale=0.6]
    \draw[->] (0,0) -- (6,0);
    \draw[->] (0,0) -- (0,3);

    \foreach \x in {0.5,1.2,2.6,3.3,4.0,4.7,5.4} {
        \draw[fill=black] (\x,0) rectangle ++(0.3,1.5);
    }

    % negative target
    \draw[fill=red] (1.9,0) rectangle ++(0.3,-1.5);
\end{tikzpicture}
\caption{Oracle}
\end{subfigure}

% -------- Panel 3 --------
\begin{subfigure}{0.45\textwidth}
\centering
\begin{tikzpicture}[scale=0.6]
    \draw[->] (0,0) -- (6,0);
    \draw[->] (0,0) -- (0,3);

    \draw[green] (0,1) -- (6,1);

    \foreach \x in {0.5,1.2,2.6,3.3,4.0,4.7,5.4} {
        \draw[fill=black] (\x,0) rectangle ++(0.3,1.5);
    }

    \draw[fill=red] (1.9,0) rectangle ++(0.3,-1.5);
\end{tikzpicture}
\caption{Averaging}
\end{subfigure}
\hfill
% -------- Panel 4 --------
\begin{subfigure}{0.45\textwidth}
\centering
\begin{tikzpicture}[scale=0.6]
    \draw[->] (0,0) -- (6,0);
    \draw[->] (0,0) -- (0,3);

    \draw[green] (0,1) -- (6,1);

    \foreach \x in {0.5,1.2,2.6,3.3,4.0,4.7,5.4} {
        \draw[fill=black] (\x,0) rectangle ++(0.3,0.8);
    }

    \draw[fill=red] (1.9,0) rectangle ++(0.3,1.5);
\end{tikzpicture}
\caption{Symmetry}
\end{subfigure}

\caption{Illustration of the Grover algorithm.}
\label{fig:grover_algo}

\end{figure}

In Fig.\ref{fig:grover_algo}, the objective is to measure the marked state shown in red (or the third one). In (a), all states are initialized in an equal superposition and therefore have the same probability of being measured. In (b), the oracle identifies the marked state and inverts the sign of its amplitude. In (c), the average amplitude of all states is considered, and in (d), the amplitudes are reflected about this average, increasing the amplitude of the marked state while decreasing those of the other states. Repeating this procedure progressively increases the probability of measuring the marked state. After a suitable number of iterations, the marked state can therefore be obtained with high probability.

It can be extended to QUBO optimization by serving as a subroutine that identifies solutions whose cost function value is below a given threshold (\cite{gilliam_grover_2021}).
In this setting, the main challenge lies in constructing the oracle that must identify the states satisfying the desired property. In general, designing such an oracle can be highly problem-dependent and technically demanding, as the objective function and the corresponding condition have to be encoded into a quantum circuit.

Grover Adaptive Search (GAS) addresses this issue by introducing a threshold-based formulation. 
Rather than constructing an oracle that directly identifies an optimal solution, the oracle only needs to mark solutions whose objective value is lower than the current threshold. 
The threshold is then progressively updated whenever a better solution is found. 
Consequently, the oracle remains relatively simple: the difficulty of the optimization is transferred to the iterative update of the threshold and to the evaluation of the objective function. 
By repeatedly applying Grover's search with the updated threshold, GAS can progressively improve the incumbent solution and eventually identify an optimal solution (\cite{gilliam_grover_2021}).

In the context of column generation, GAS can be employed to detect columns with negative reduced costs. 
In this case, a single application of the algorithm is typically sufficient, where the oracle identifies solutions corresponding to negative reduced-cost columns (i.e. a threshold of 0).

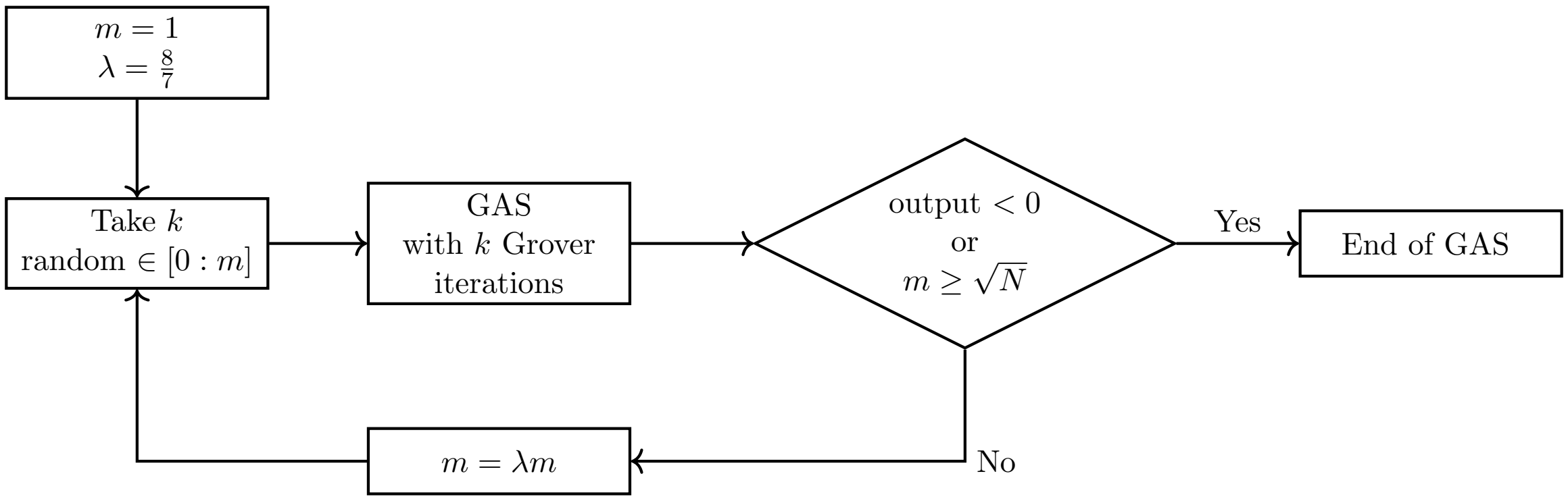
\begin{figure}[H]
    \centering
    \begin{tikzpicture}[
        scale=0.8,
        transform shape,
        node distance=1.2cm,
        box/.style={
            rectangle,
            draw,
            thick,
            align=center,
            minimum width=3.2cm,
            minimum height=0.8cm
        },
        decision/.style={
            diamond,
            draw,
            thick,
            aspect=2,
            align=center
        },
        arrow/.style={->, thick}
    ]

    % Main flow
    \node[box] (init) {$m = 1$ \\ $\lambda = \frac{8}{7}$};
    
    \node[box, below=of init] (random) 
        {Take $k$ \\random $\in [0:m]$};
    
    \node[box, right=of random] (GAS) 
        {GAS \\ with $k$ Grover \\ iterations};
    
    \node[decision, right=1.5cm of GAS] (mesure) 
        { output $<0$ \\ or \\ $m \geq \sqrt{N}$};
    
    \node[box, right=1.5cm of mesure] (end) 
        {End of GAS };

    % Increment block below
    \node[box, below=1.5cm of GAS] (incrm) 
        {$m = \lambda m$};

    % Main arrows
    \draw[arrow] (init) -- (random);
    \draw[arrow] (random) -- (GAS);
    \draw[arrow] (GAS) -- (mesure);
    \draw[arrow] (mesure) -- node[above]{Yes} (end);

    % Loop
    \draw[arrow] (mesure.south) |- (incrm.east)
        node[midway,right]{No};
    
    \draw[arrow] (incrm.west) -| 
        ([yshift=-0.5cm]random.south) -- 
        (random.south);

    \end{tikzpicture}

    \caption{Grover-based framework to find a negative reduced-cost column. 
    The parameter $\lambda$ is the increment used to define the range from which 
    the number of Grover iterations is randomly selected. The parameter $N$ denotes 
    the number of qubits in the entire framework. The stopping condition 
    $m \geq \sqrt{N}$ ensures that the algorithm retains a quadratic speedup.}
    \label{fig:adaptive_gas}
\end{figure}

Nevertheless, the efficiency of Grover's algorithm depends on the number of iterations. For an unstructured search problem with $N$ possible items and $t$ marked items, the optimal number of iterations is $\lfloor\frac{\pi}{4}\sqrt{\frac{N}{t}}\rfloor$ (\cite{boyer_tight_1998}).
However, the number of marked elements ($t$) is generally unknown a priori. To overcome this limitation, \cite{boyer_tight_1998} proposed an adaptive strategy, illustrated in Fig. \ref{fig:adaptive_gas}, that progressively increases the range of possible numbers of Grover iterations.

In this framework, the algorithm starts with a small value $m$ (the maximum number of iterations) and randomly selects a number of Grover iterations $k \in [0,m]$. If no negative reduced-cost column is found, $m$ is increased by a factor $\lambda$ (must lie between 1 and 4/3 (\cite{boyer_tight_1998}), and a new value of $k$ is selected. This process is repeated until either a negative reduced-cost column is found or the maximum number of iterations ($m$) reaches $\sqrt{N}$, where $N$ denotes the number of elements in the search space. Once a negative reduced-cost column is found, the corresponding number of Grover iterations can be retained as the optimal one and used to search additional solutions. This adaptive scheme allows GAS to adjust the number of iterations to the unknown structure of the search problem while preserving the quadratic speedup of Grover's search.

\subsection{Matrix Generation}
\label{Sec:Lit_Matrix_Gen}

To address BQP (\ref{eq:BQP}), \cite{bettiol_mining} proposed a Matrix Generation scheme. Unlike classical column generation, where columns generally correspond to feasible solutions or patterns of a subproblem, the decomposition is performed in matrix space: each column is a rank-one matrix $x_px_p^\top$ associated with a feasible solution $x_p$, with $p \in \mathcal{P}$ where $\mathcal{P}$ denotes the set of feasible solutions. This formulation exploits the sparse structure of the problem by considering the convex hull of matrices generated by binary vectors, building on the polyhedral properties of the Boolean Quadratic Polytope (\cite{Padberg1989}).

More precisely, introducing the matrix variable $X=xx^\top$ transforms the quadratic objective and constraints into linear functions of $X$. The matrix variable is then represented as a convex combination of rank-one matrices associated with binary solutions. The resulting formulation is

\begin{equation}
\begin{aligned}
\max \quad & \langle Q,X \rangle \\
\text{s.t.} \quad & \langle A_i , X \rangle \le b_i \quad & \forall i \in \mathcal{I} & \quad [\rho] \\
& X = \sum_{p \in \mathcal{P}} \lambda_p (x_p x_p^\top)  \\
& \sum_{p \in \mathcal{P}} \lambda_p = 1  & & \quad [\pi_0]\\
& \lambda_p \ge 0 \quad & \forall p \in \mathcal{P}
\end{aligned}
\label{eq:master}\hspace{3mm},
\end{equation}
where $\langle Q,X\rangle$ is the Hilbert product, $\mathcal{P}$ is the set of feasible solutions, and $\lambda_p$ are the corresponding convex-combination weights. The dual variable $\rho_i$ is associated with the $i$-th constraint $\langle A_i,X\rangle\leq b_i$, while $\pi_0$ is associated with the convexity constraint $\sum_{p\in\mathcal{P}}\lambda_p=1$. The equality defining $X$ is not associated with a dual variable, as $X$ is substituted by its convex-combination representation in both the objective function and the constraints, thereby eliminating $X$ from the resulting formulation. To make this representation explicit, \cite{bettiol_mining} define, for each feasible solution $x_p$, the corresponding rank-one matrix $X_p = x_p x_p^\top$.
Substituting $X$ into the objective and constraints yields the following master problem:

\begin{equation}
\begin{aligned}
\max \quad & \sum_{p\in\mathcal{P}}\langle Q,X_p \rangle \lambda_p \\
\text{s.t.} \quad & \sum_{p\in\mathcal{P}} \langle A_i , X_p \rangle\lambda_p \le b_i \quad & \forall i \in \mathcal{I} & \quad [\rho] \\
& \sum_{p \in \mathcal{P}} \lambda_p = 1  & & \quad [\pi_0]\\
& \lambda_p \ge 0 \quad & \forall p \in \mathcal{P}
\end{aligned}
\label{eq:master_without_X}\hspace{3mm}.
\end{equation}

Since the number of binary solutions is exponential in $n$, the complete set $\mathcal{P}$ cannot generally be enumerated explicitly. Matrix Generation therefore relies on column generation to construct this representation dynamically.
At each iteration, a Restricted Master Problem (RMP) is solved using only a subset of the available matrices. Its dual solution $(\rho^*,\pi_0^*)$ defines a pricing problem that searches for a new matrix with improving reduced cost. In the formulation of \cite{bettiol_mining}, the pricing problem takes the form of a QUBO:
\begin{equation}
\begin{aligned}
\max \quad & x^\top\left(Q-\sum_{i\in\mathcal{I}}\rho_i^* A_i\right)x- \pi_0^* \\
\quad & x\in \{0,1\}^n.
\end{aligned}
\label{eq:pricing}\hspace{3mm}.
\end{equation}

If the optimal value of the pricing problem indicates that an improving matrix exists, the corresponding rank-one matrix $xx^\top$ is added to RMP. The restricted master problem is then re-optimized, yielding new dual variables and a new pricing problem. This process is repeated until no improving matrix can be generated, at which point the matrix generation procedure has reached the optimum of the relaxation of the master problem (\ref{eq:master}).

The main computational challenge of this approach therefore lies in the pricing problem. Although the master problem is linear in the matrix variables, each pricing step requires solving a QUBO over $n$ binary variables. This makes the pricing problem a natural candidate for quantum optimization methods. In the following, we investigate the use of quantum algorithms to generate promising matrices, while retaining the classical master problem to verify the matrix generation procedure.

\section{Hybrid Matrix Generation}
\label{Sec:Hybrid_Matrix_Generation}
%The fact that quantum algorithms can be used to solve heuristically QUBOs %such as (\ref{eq:pricing}) 
%motivates the development of hybrid approaches capable of solving BQP while retaining %(deterministic) 
%optimality guarantees.

The promise of quantum algorithms for solving QUBO instances motivates the development of hybrid approaches that aim to accelerate the solution of BQP while retaining optimality guarantees. 
We propose an hybrid approach in Sec.~\ref{sec:hybrid} and assess it numerically in Sec.~\ref{Sec:MG_result}.

\subsection{Hybrid Matrix Generation process}\label{sec:hybrid}

The framework presented %studied 
in this paper is built upon the matrix generation method introduced by \cite{bettiol_mining}, in which the pricing problems are formulated as QUBOs %problems, 
as explained in Sec.~\ref{Sec:Lit_Matrix_Gen}.
The idea is to combine classical algorithms with quantum algorithms to take advantage of both.

\begin{figure}[h]
\centering
\begin{tikzpicture}[scale=0.6, transform shape,
    node distance=1cm,
    box/.style={rectangle, draw, thick, align=center, minimum width=4cm, minimum height=0.8cm},
    decision/.style={diamond, draw, thick, aspect=2, align=center},
    arrow/.style={->, thick}
]

\node[box] (init) {Initial set of variables};
\node[box, below=of init] (rmp) {Solve RMP};
\node[box, below=of rmp] (sub) {Solve Pricing Problem \\ with Quantum Algorithm};
\node[box, left=1cm of sub](add) {Add new variables};
\node[decision, below=1.2cm of sub] (dec) {Positive cost?};
\node[box, below=1cm of dec] (classique) {Solve Pricing Problem \\ with classic solver};
\node[decision, below=1cm of classique] (findclass) {Positive cost ?};
\node[box, right=2cm of findclass] (opt) {Optimality};

\draw[arrow] (init) -- (rmp);
\draw[arrow] (rmp) -- (sub);
\draw[arrow] (sub) -- (dec);
\draw[arrow] (classique.south) -- (findclass.north);
\draw[arrow] (findclass.west) -| (add.south);
\draw[arrow] (findclass.east) -- node[above]{No} (opt);

\draw[arrow] (add.north) |- (rmp.west);
\draw[arrow] (dec.south) -- node[right]{No} (classique.north);
\draw[arrow] (dec.west)  -| node[left]{Yes} (add.south);

\end{tikzpicture}
\caption{Scheme of the hybrid matrix generation framework.}
\label{fig:hybrid_matrix_generation}
\end{figure}
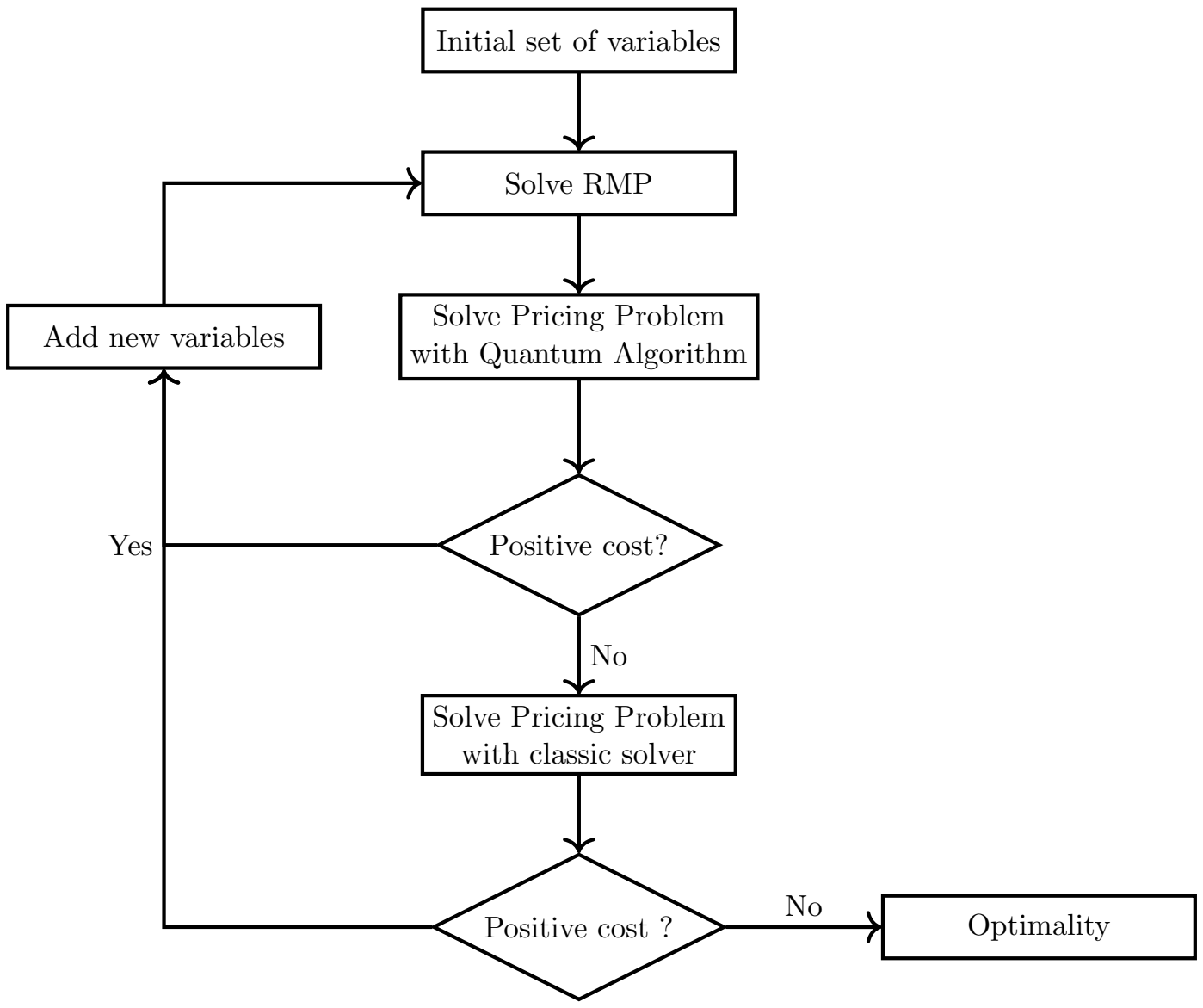

In the proposed framework, we keep the same formulation than \cite{bettiol_mining} for the master problem (\ref{eq:master}) and for the pricing problem (\ref{eq:pricing}). Quantum algorithms are used to heuristically search for positive reduced cost matrices. As discussed in Sec.~\ref{Sec:quantum_for_qubo}, the quantum approaches can instead be formulated to search for negative reduced-cost solutions; the two formulations are equivalent up to a change of sign in the objective function. %This 
Our approach is illustrated in Fig.~\ref{fig:hybrid_matrix_generation}.

The core %main 
idea is to use a quantum algorithm as a heuristic to solve the pricing problem. Indeed, by leveraging the binary nature of quantum solutions, quantum algorithms have the potential to solve binary optimization problems more quickly %efficiently 
than classical solvers. At each iteration the restricted master problem (RMP) is first solved classically, and the corresponding pricing problem %with the new dual variables 
is submitted to a quantum algorithm. If a solution with a positive reduced cost is found, the corresponding matrix is added to the RMP and the process continues. However, if no solution with positive reduced cost is found by the quantum algorithm we cannot conclude that the process reaches optimality because of the heuristic side of quantum algorithm.
Whenever the quantum algorithm does not return a new matrix %, as illustrated in Fig.\ref{fig:hybrid_matrix_generation}, 
the pricing problem is solved again using (this time) an exact classical solver. If the classical solver cannot find a new matrix either, we conclude that we reached %the 
optimality and stop the process. Otherwise, we add the new matrix to the RMP and repeat the process. Hence, quantum algorithms are used to accelerate the search for good matrices, while classical optimization is retained as a verification mechanism to preserve the optimality guarantee of the overall procedure.

%The processus is similar to the one proposed by \cite{da_silva_coelho_quantum_2023} where classical techniques are still used to solve master problem. 
%The main difference is the formulation used as master problem and pricing problem.
%\silvia{this whole paragraph needs to be rewritten. We need to 1) acknowledge the work of others; 2) clearly state the differences (right now it's too vague and written in two different sentences); 3) avoid repeating what we have just described above. Right now, everything above this point is vague, and everything below is a repetition. As I have not read in detail the other paper, I think it's best if Baptiste rewrites the paragraph.}
%In our framework, the stopping criterion is always verified using classical computation. This classical verification is motivated by the heuristic nature of the quantum algorithms employed for the pricing problem. Whenever the quantum algorithm fails to identify a matrix with positive reduced cost, the pricing problem is solved classically to certify that no such matrix exists. If a positive reduced-cost column is found instead, it is added to the Restricted Master Problem and the column generation process continues.
%This guarantees the Master Problem optimality of the solution provided by the procedure.

Our framework shares the general hybrid quantum-classical philosophy of the approach proposed by \cite{da_silva_coelho_quantum_2023}. However, their approach is specifically tailored to the Minimum Vertex Coloring Problem, relying on a set-partitioning formulation whose pricing problem reduces to a Maximum Weight Independent Set problem and does not guarantee the exactness of the decomposition value. In contrast, our framework is based on a more general decomposition scheme (\cite{bettiol_mining}), which is not restricted to this particular problem structure and allows the integration of quantum optimization algorithms into different pricing formulations.

\subsection{Experimental Results}
\label{Sec:MG_result}
We evaluate the hybrid matrix generation framework on the Sonet instances provided in \cite{sonet_instances}. These instances have quadratic objective matrices that exhibit a block-diagonal structure. This structure allows the problem to be naturally decomposed into smaller subproblems while preserving the interactions within each block. This decomposition enables us to evaluate the framework on larger instances, as the current limitation is primarily imposed by the size of the subproblems that can be handled by quantum algorithms \cite{quantum_challenge}.

To ensure reproducibility and facilitate further research, the code used to implement the proposed framework and conduct the experiments is publicly available (\cite{Deshayes2026HybridMatrixGeneration}).
For the classical optimization components, namely the restricted master problem (RMP) and the verification of the pricing solutions, we use the CPLEX optimizer v22.1.1 (\cite{cplex_cpp_documentation}). %This choice is motivated by the work of \cite{bettiol_mining}, who used CPLEX for the same optimization framework. In addition, their implementation was made available to us and was used as the basis for the classical components of our experiments. 
We retain CPLEX for reproducibility and comparison purposes, as it was used by \cite{bettiol_mining} within the same optimization framework. Their implementation was made available to us and served as the basis for the classical components of our experiments. To ensure a fair comparison, all approaches were rerun on the same machine.
The quantum pricing problems are solved using two approaches: quantum annealing (QA) and the Quantum Approximate Optimization Algorithm (QAOA).

All experiments were conducted on Magi (\cite{magi_hpc_documentation}).The experiments were run on compute nodes equipped with two Intel(R) Xeon(R) CPU E5-2650 v3 processors at 2.30 GHz, providing 40 cores and 64 GB of RAM. The QA experiments use the D-Wave quantum computing simulator (\cite{dwave_dimod_documentation}). While the QAOA experiments are performed using the PennyLane Python library (\cite{pennylane}), the algorithm is configured with three layers ($p=3$) to limit simulation time. 

Thus, the reported results (Tab.~\ref{tab:Hybrid_matrix_generation_results}) are obtained entirely through simulation and do not involve execution on real quantum hardware. In particular, execution times for the quantum pricing problems should not be interpreted as representative of those achievable on actual quantum devices. We therefore focus primarily on the number of calls to the classical pricing solver.
 This quantity provides an indication of how frequently the quantum procedure fails to identify an improving matrix and consequently requires classical verification. A lower number of classical calls indicates that the quantum procedure is able to identify improving matrices more consistently, thereby reducing the reliance on the exact classical solver. However, this metric should be interpreted as an indicator of the potential benefit of the quantum component rather than as a direct measure of computational speed-up.

\begin{table}[htbp]
\centering
\scriptsize
\begin{tabular}{|l|c|c|c|c|c|c|c|c|}
\hline
& \multicolumn{2}{c|}{\textbf{Classical}} & \multicolumn{2}{c|}{\textbf{QA}} & \multicolumn{2}{c|}{\textbf{QAOA}} \\
\hline
input\_name & \# pricing & CPU time & \# pricing & classical calls & \# pricing & classical calls  \\
\hline

%ins.16.v1 & - - & - - & 323 & 131  & - - & - - \\
ins.16.v2 & 155 & 1.9 & 255 & \textbf{90} & 172 & 125 \\
ins.16.v3 & 32 & 1.1 & 85 & \textbf{21} & 298 & 231  \\
ins.16.v5 & 32 & 1.1 & 85 & \textbf{21} & 195 & 142  \\
ins.16.v6 & 32 & 0.2 & 85 & \textbf{21} & 317 & 273  \\
\hline

ins.17.v1 & 112 & 0.9 & 198 & \textbf{68} &  330 & 271  \\
ins.17.v2 & 138 & 1.6 & 198 & \textbf{49} &  128 & 75 \\
ins.17.v3 & 40 & 1.5 & 108 & \textbf{26} & 193 & 139 \\
ins.17.v5 & 62 & 3.4 & 90 & \textbf{23} & 100 & 55  \\
ins.17.v6 & 64 & 3.4 & 90 & \textbf{24} & 117 & 68  \\
\hline

ins.18.v1 & 292 & 3.6 & 967 & \textbf{102} &  730 & 284  \\
ins.18.v2 & 166 & 3.2 & 399 & 167 &  271 & \textbf{141}  \\
ins.18.v3 & 37 & 0.4 & 95 & \textbf{26} & 631 & 568 \\
ins.18.v5 & 37 & 0.6 & 95 & \textbf{26} & 398 & 331  \\
ins.18.v6 & 37 & 1.6 & 95 & \textbf{26} & 431 & 367  \\
\hline

ins.19.v1 & 78 & 1.3 & 200 & \textbf{57} & 361 & 297\\
ins.19.v2 & 133 & 2.0 & 340 & \textbf{132} & 566 & 491 \\
ins.19.v3 & 114 & 1.5 & 300 & \textbf{70} & 405 & 354  \\
ins.19.v5 & 114 & 2.1 & 300 & \textbf{70} & 451 & 389  \\
ins.19.v6 & 145 & 6.5 & 300 & \textbf{70} & 502 & 441  \\
\hline

ins.20.v1 & 194 & 8.5 & 336 & \textbf{92} & 308 & 235 \\
ins.20.v2 & 209 & 4.5 & 483 & \textbf{158} & 326 & 234  \\
ins.20.v3 & 57 & 0.4 & 210 & \textbf{57} & 734 & 649 \\
ins.20.v5 & 57 & 0.4 & 210 & \textbf{57} & 1063 & 986 \\
ins.20.v6 & 57 & 0.4 & 210 & \textbf{57} & 733 & 648 \\
\hline

ins.21.v1 & 350 & 19.1 & 616 & \textbf{238} & 534 & 441 \\
ins.21.v2 & \textbf{355} & 15.1 & 776 & 401 & 527 & 427 \\
ins.21.v3 & \textbf{36} & 0.7 & 946 & 440 & 828 & 742  \\
ins.21.v5 & 51 & 1.7 & 110 & \textbf{32} & 546 & 469  \\
ins.21.v6 & 45 & 3.5 & 110 & \textbf{29} & 255 & 188  \\
\hline

ins.22.v1 & 354 & 16.7 & 621 & \textbf{211} & 474 & 396  \\
ins.22.v2 & 382 & 22.1 & 630 & \textbf{272} & 509 & 407  \\
ins.22.v3 & 48 & 3.3 & 138 & \textbf{31}  & 374 & 306  \\
ins.22.v5 & 48 & 3.4 & 138 & \textbf{31}  & 346 & 283 \\
ins.22.v6 & 48 & 2.4 & 138 & \textbf{31}  & 376 & 282 \\
\hline

ins.23.v3 & 59 & 1.3 & 168 & \textbf{35} & 793 & 690  \\
ins.23.v5 & 59 & 1.3 & 168 & \textbf{35} & 1361 & 1290  \\
ins.23.v6 & 59 & 1.3 & 168 & \textbf{35} & 813 & 707  \\
\hline

ins.24.v1 & 657 & 37.0 & 2712 & \textbf{381} &  1380 & 1289  \\
ins.24.v2 & \textbf{382} & 10.2 & 1675 & 432 & 1372 & 1260 \\
ins.24.v3 & 58 & 2.7 & 150 & \textbf{35} & 710 & 623 \\
ins.24.v5 & 58 & 2.7 & 150 & \textbf{35} & 688 & 594 \\
ins.24.v6 & 58 & 1.2 & 150 & \textbf{35} & 546 & 463 \\
\hline

ins.25.v1 & 712 & 34.2 & 1144 & \textbf{381} & 869 & 776 \\
ins.25.v2 & 516 & 13.1 & 1240 & \textbf{432} &  1135 & 1050  \\
ins.25.v3 & 52 & 10.2 & 130 & \textbf{35} &  394 & 329 \\
ins.25.v5 & 52 & 10.1 & 130 & \textbf{35} &  441 & 333 \\
ins.25.v6 & 52 & 7.5 & 130 & \textbf{35} & 411 & 324  \\
\hline

\end{tabular}%

\caption{Results  of the Hybrid Matrix Generation with QA and QAOA as pricing solver and results of Classical Matrix Generation as comparison. The column ``\# pricing'' is for each methods the total number of pricing problems solved (with quantum solver or classical solver). For hybrid method ``\# classical calls'' is the details of the number of time we call a classical solver for the pricing problem. }
\label{tab:Hybrid_matrix_generation_results}
\end{table}

Overall, both QA and QAOA can be successfully integrated into the hybrid matrix generation framework and reach %the 
optimality. 
For the majority of the instances, most pricing problems are solved by the quantum procedure, meaning that quantum algorithm finds a promising solution most of the time. A limited number of instances exhibit a significantly larger number of classical calls, suggesting that some pricing problems are more difficult to solve consistently %reliably 
with the quantum approaches considered. Compared with the purely classical column generation approach, the QA-based hybrid matrix generation framework significantly reduces the number of pricing problems that need to be solved by classical solvers. In contrast, the QAOA-based approach rarely reduces this number, and when it does, the reduction is generally modest.

We also considered the use of Grover's algorithm as an alternative quantum approach for solving the pricing problems, but chose not to include the results in the table. 
%In particular, 
Grover's adaptive search procedure is attractive in this context because the oracle can be designed to identify all solutions whose reduced cost satisfies the desired criterion, allowing the amplitude of promising solutions to be amplified. This makes GAS algorithm particularly relevant for the pricing problem, as it can facilitate the identification of multiple improving matrices in a single iteration, allowing several matrices to be added to the RMP simultaneously rather than generating them one at a time.
However, the practical use of GAS algorithm proved significantly more demanding than the approaches considered above. The construction and repeated applications of the oracle, together with the number of Grover iterations required for the amplitude amplification step, resulted in substantial computational and memory requirements, even when the algorithm is simulated classically. In our experiments, this limited its practical use to very small instances and made it unsuitable for the larger instances considered in this study.

More generally, the size of the pricing problem represents a fundamental limitation for all the quantum approaches considered in this section. As the number of binary variables increases, the number of qubits required to represent the search space and the associated computational resources grows rapidly (i.e., linearly on quantum hardware and exponentially for classical simulation). Consequently, the instances considered in this section are deliberately relatively small and should primarily be viewed as a proof of concept for the hybrid matrix generation framework rather than as a scalability study.

To address this limitation, the next section introduces a decomposition approach designed to split the original problem into smaller subproblems. The objective is to preserve the benefits of the hybrid matrix generation framework while reducing the size of the pricing problems submitted to quantum algorithms, thereby making the approach more compatible with current and near-term quantum hardware capabilities.

\section{Max Cut Decomposition}
\label{Sec:Max-Cut_Decomposition}
Having presented the hybrid matrix generation scheme and its underlying principles, we now turn our attention to one of
the key factors affecting its practical performance: the size of the generated subproblems. While the algorithm
is applicable to a broad class of optimization problems, the size of the subproblems is a critical bottleneck
for quantum algorithms. % Current quantum devices provide from tens to several thousand physical qubits, depending on the technology, but the number of qubits that can be effectively exploited remains limited by noise, connectivity, and hardware architecture (\cite{ichikawa2024current}). \silvia{to be checked later: if this last sentence is useful or rather a repetition}

Moreover, since large-scale quantum computers are not yet available, quantum algorithms
are often evaluated through classical simulations. Such simulations are computationally demanding, as the
memory and computational requirements grow exponentially with the number of qubits, classical full-state-vector simulations are generally limited to a few tens of qubits, typically around 30--40 qubits on high-performance computing systems (\cite{miller2025phase2}). 
As a result, the size
of the subproblems is also constrained by the resources available for simulation, further limiting the scale of the
experiments that can be performed.
Nevertheless, to investigate how the proposed framework can address this limitation, we focus in this %the following 
section on the Maximum Cut (Max Cut) problem. Its quadratic structure and natural graph representation provide a suitable setting for studying the decomposition of large instances into smaller subproblems that can be handled by quantum algorithms.

\subsection{Max Cut}

%In this second part of the paper, we will focus on the Max Cut problem.
The Max Cut problem is a fundamental NP-hard combinatorial optimization problem (\cite{garey_simplified_1976}). Given a weighted graph $G=(V,E)$, the objective is to partition the vertices into two sets so as to maximize the total weight of edges connecting the two sets. Using binary variables to represent the partition, Max Cut can be naturally formulated as a Quadratic Unconstrained Binary Optimization (QUBO) problem: 
\begin{equation}
    \begin{aligned}
        \max \quad &
        \sum_{(i,j) \in E} w_{ij}
        (x_i+x_j-2x_ix_j)\\
        \text{s.t.}\quad &
        x_i \in \{0,1\}
        \qquad \forall i\in V
    \end{aligned}
    \label{maxcut}
\end{equation}

where $w_{ij} \in \mathbb{R}$ is the weight of the edge $(i,j) \in E$.
This formulation has made Max Cut a standard benchmark for both classical and quantum optimization methods, including QAOA and other quantum approaches (\cite{farhi_quantum_2014,gilliam_grover_2021}). On the classical side, exact approaches include integer linear programming formulations, to be tackled with tailored branch-and-cut and cutting-plane methods, but also heuristic and approximation algorithms have also been extensively studied. In particular, specialized branch-and-cut methods have been shown to solve large sparse Max Cut and QUBO instances to optimality in favorable cases (\cite{0-1programming}).

Another important approach relies on semidefinite programming (SDP). By replacing each binary variable with a unit vector, the quadratic Max-Cut formulation can be relaxed into a semidefinite program. 
%More precisely, each binary variable $x_i$ is replaced by a vector $v_i$ satisfying $||v_i||_2=1$, hence the product $x_ix_j$ is replaced by the inner product $v_i^\top v_j$ \silvia{I would remove this sentence, it adds details that we don't use (nor need)}. 
This relaxation is at the core of the seminal approximation algorithm of \cite{Goemans_Williamson}, which combines the SDP relaxation with randomized hyperplane rounding and achieves the optimal %an 
approximation ratio granted that the Unique Games Conjecture is true (\cite{Khot}). SDP relaxations have since become a standard tool for obtaining strong bounds for Max Cut and other combinatorial optimization problems (\cite{vandenberghe1996}). Nevertheless, the higher computational cost of solving large SDP relaxations motivates the investigation of decomposition approaches that exploit the %graph 
structure of the graph representing the instance while keeping the resulting subproblems tractable.

\subsection{New decomposition into subgraphs}

To limit the size of the pricing problems, we decompose the original graph into a collection of smaller subgraphs. The decomposition must satisfy two requirements. First, the size of each subgraph must remain below a prescribed limit, which may for example be determined by the available quantum resources. Second, all edges of the original graph must be represented in the decomposition. The latter requirement is essential since each edge contributes to the Max Cut objective and must therefore be accounted for in at least one subproblem.

Let $G=(V,E)$ denote the original graph and let
$G_k=(V_k,E_k)$, $k\in{1,\ldots,K}$, denote the resulting subgraphs. Let $K$ remain arbitrary for the moment, as its value cannot be directly controlled and will be discussed later. We therefore require an edge cover of the original graph:
\begin{equation}
E = \bigsqcup_{k=1}^{K} E_k,
\label{partitioning}
\end{equation}
where by $\bigsqcup$ we denote the disjoint union.

In contrast to the edge sets, the vertex sets $V_k$ are not required to be disjoint. In fact, vertices may belong to several subgraphs. Such overlaps arise naturally when extending the initial vertex partition in order to cover edges crossing between different subgraphs.

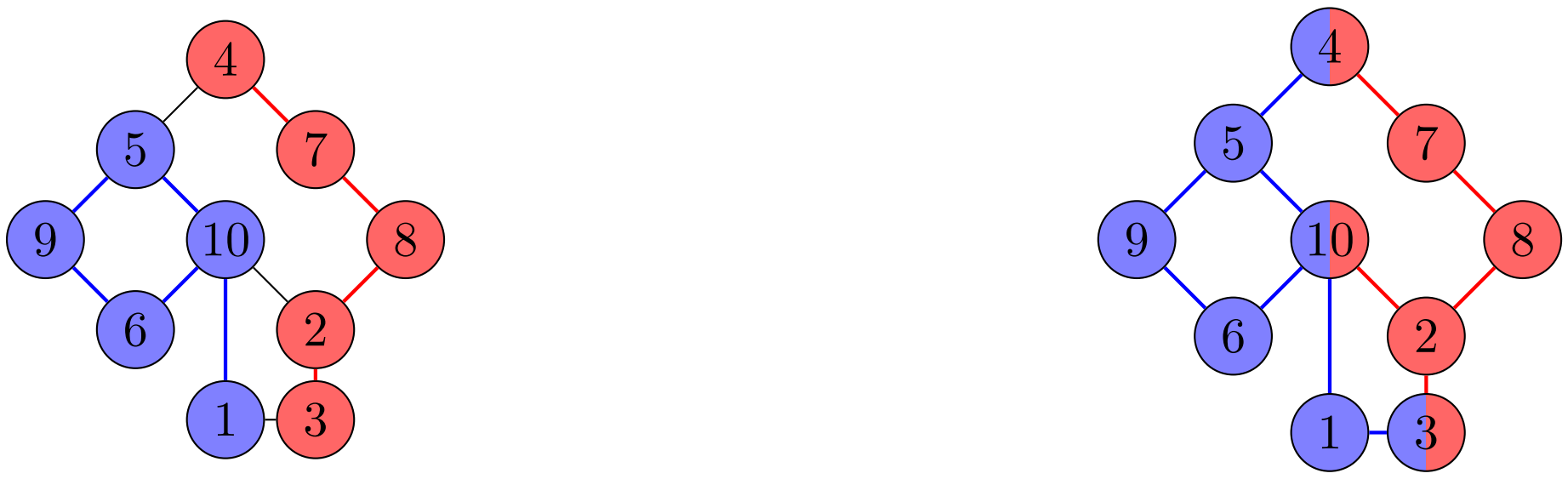
\begin{figure}[h]
\centering

\begin{minipage}{0.48\textwidth}
\centering
\begin{tikzpicture}[scale=0.7,
every node/.style={circle, draw, minimum size=6mm, inner sep=1pt}]
% --- graphe 1 ---
\node[fill=blue!50] (5) at (0,2) {5};
\node[fill=blue!50] (9) at (-1,1) {9};
\node[fill=blue!50] (6) at (0,0) {6};
\node[fill=blue!50] (10) at (1,1) {10};
\node[fill=blue!50] (1) at (1,-1) {1};

\node[fill=red!60] (4) at (1,3) {4};
\node[fill=red!60] (7) at (2,2) {7};
\node[fill=red!60] (8) at (3,1) {8};
\node[fill=red!60] (2) at (2,0) {2};
\node[fill=red!60] (3) at (2,-1) {3};

\draw[blue, thick] (5)--(9);
\draw[blue, thick] (9)--(6);
\draw[blue, thick] (5)--(10);
\draw[blue, thick] (6)--(10);
\draw[blue, thick] (10)--(1);

\draw (5)--(4);
\draw (10)--(2);
\draw (1)--(3);

\draw[red, thick] (4)--(7);
\draw[red, thick] (7)--(8);
\draw[red, thick] (2)--(3);
\draw[red, thick] (2)--(8);

\end{tikzpicture}
%\caption*{KaHIP's Partitionning}
\end{minipage}
\hfill
\begin{minipage}{0.48\textwidth}
\centering
\begin{tikzpicture}[
    scale=0.75,
    cutAB/.style={
    circle,
    draw,
    minimum size=6mm,
    path picture={
      \fill[blue!50]
        (path picture bounding box.south west)
        rectangle
        ($(path picture bounding box.north)+(0,-0)$);
      \fill[red!60]
        ($(path picture bounding box.south)+(0,0)$)
        rectangle
        (path picture bounding box.north east);
        }
    },
    every node/.style={circle, draw, minimum size=6mm, inner sep=1pt}
]

% (copie identique du graphe)
\node[fill=blue!50] (5) at (0,2) {5};
\node[fill=blue!50] (9) at (-1,1) {9};
\node[fill=blue!50] (6) at (0,0) {6};
\node[cutAB] (10) at (1,1) {10};
\node[fill=blue!50] (1) at (1,-1) {1};

\node[cutAB] (4) at (1,3) {4};
\node[fill=red!60] (7) at (2,2) {7};
\node[fill=red!60] (8) at (3,1) {8};
\node[fill=red!60] (2) at (2,0) {2};
\node[cutAB] (3) at (2,-1) {3};

% Blue edges
\draw[blue, thick] (5) -- (9);
\draw[blue, thick] (9) -- (6);
\draw[blue, thick] (5) -- (10);
\draw[blue, thick] (6) -- (10);
\draw[blue, thick] (10) -- (1);

% Black edges
\draw [blue, thick] (5) -- (4);
\draw [red, thick] (10) -- (2);
\draw [blue, thick](1) -- (3);

% Red edges
\draw[red, thick] (4) -- (7);
\draw[red, thick] (7) -- (8);
\draw[red, thick] (2) -- (3);
\draw[red, thick] (2) -- (8);

\end{tikzpicture}
%\caption*{Final edge partitioning}
\end{minipage}

\caption{Edge partitioning process. The first graph shows the balanced vertex partition computed by KaHIP. The second graph presents the resulting edge partition after applying the edge-completion heuristic, which extends the vertex partitions to cover all edges and naturally introduces overlaps between subgraphs.}
\label{edgpe_partitionning_process}

\end{figure}

Finding a balanced decomposition (in number of nodes) satisfying the edge-covering condition is computationally challenging (\cite{MIYAZAWA2021826}). We therefore adopt a two-step heuristic, illustrated in Fig.~\ref{edgpe_partitionning_process}. 
First, we use KaHIP (\cite{kahip}) to compute a balanced partition of the vertices into disjoint parts while minimizing the number of edges crossing between subgraphs. %parts. 
This provides an initial decomposition with controlled subgraph sizes and a small number of cut edges. However, a standard vertex partition does not necessarily cover all the edges. 
In fact, the edges whose endpoints end up in different subgraphs do not appear in the decomposition.
%crossing between different \siltex{subgraphs} %parts 
%(i.e.these edges have one endpoint in each part and consequently do not belong to either induced subgraph).

We therefore perform an edge-completion procedure after the partition produced by KaHIP. 
For each edge that is not %yet 
covered, one of its endpoints is added to one existing subgraph whenever this can be done without exceeding the prescribed size limit. If it is not possible, we create a new subgraph and add the two endpoints %vertices 
of the edge. 
This operation extends the initial subgraphs decomposition and ensures that every edge of the original graph belongs to at least one subgraph while limiting the size of each subgraph (i.e., the number of nodes). 
As a consequence, some vertices can be shared by several subgraphs (Fig.~\ref{edgpe_partitionning_process}), creating the intersection constraints present in formulation (\ref{eq:quadratic_maxcut_intersect}) which will be described next.
We remark that the number of subgraphs is not fixed in advance. 
Indeed, KaHIP is initially provided with a target number of partitions, computed from the number of vertices and the prescribed size limit. This value is used only as an initial estimate. 
%During 
As explained in the previous paragraph, the edge-completion procedure might increase this value, if an uncovered edge cannot be assigned to any existing subgraph without violating the size limit. %, a new subgraph is created. 
Consequently, the final number of subgraphs may exceed the initial number generated by KaHIP.%}

The resulting decomposition can then be incorporated into the Max Cut formulation. 
We need to define first %We define 
the set of overlapping vertices: %as:
\begin{equation}
    \mathcal{O} = \left\{ i \in V  :  \left\{ k \;:\; i \in V_k \right\} \ge 2 \right\}.\\
    \label{Intersection}
\end{equation}Since a vertex in $\mathcal{O}$ %the overlapping set (\ref{Intersection}) 
may occur in several subgraphs, separate binary variables $x_i^k$ can allow different assignments for the same original vertex. We therefore introduce a global binary variable $z_i$ for each vertex $i$ in the overlapping set, and impose consistency constraints between the local and global variables. The resulting formulation, referred to as the Quadratic Binary formulation with Intersection (QBI), is given by
    \begin{equation}
    \begin{aligned}
    \max \quad & \sum_{k=1}^{K} \sum_{(i,j) \in E_k} w_{ij} ( x_i^k + x_j^k - 2x_i^k x_j^k) \\
    \text{s.t} \quad & x_i^k = z_i & \forall k, \forall i \in \mathcal{O} \cap V_k \\
    & x_i^k \in \{0,1\} & \forall k, \forall i \in V_k \\
    & z_i \in \{0,1\} & \forall i \in \mathcal{O}
    \end{aligned}   \label{eq:quadratic_maxcut_intersect}
    \hspace{3mm}.
    \end{equation}
Here, $x_i^k$ indicates the side of the cut to which vertex $i$ is assigned within subgraph $G_k$, while $z_i$ provides a common assignment for vertices shared by multiple subgraphs. The consistency constraints ensure that all occurrences of an overlapping vertex receive the same assignment. Since the edge sets form an edge cover of $E$, every edge of the original graph is represented exactly once in the objective function, while the intersection constraints preserve the consistency of vertex assignments across subgraphs.

    \begin{proposition}
        The continuous relaxation of the Quadratic Binary formulation with Intersection (QBI) (\ref{eq:quadratic_maxcut_intersect}) is equivalent to the continuous relaxation of the QUBO formulation (\ref{maxcut}).
        \label{egalite_relaxation}
    \end{proposition}

\begin{proof}
    Let's begin with the continuous relaxation of QBI (\ref{eq:quadratic_maxcut_intersect}). We can write it as :
    \begin{equation}
    \begin{aligned}
        \max \quad & \sum_{k=1}^{K} \sum_{(i,j) \in E_k} w_{ij} ( x_i^k + x_j^k - 2x_i^k x_j^k) \\
        \text{s.t} \quad & x_i^k = z_i & \forall k, \forall i \in \mathcal{O} \cap V_k \\
        & 0 \le x_i^k \le 1 & \forall k, \forall i \in V_k \\
        & 0 \le z_i \le 1 & \forall i \in \mathcal{O}
    \end{aligned}
    \end{equation}
    First, for every vertex $i \in \mathcal{O}$, the constraints
    $x_i^k = z_i$ enforce the consistency of all local copies of $i$ across the subgraphs containing it. Hence, all variables $x_i^k$ associated with vertices in $\mathcal{O}$ can be replaced by the single global variable $z_i$.

    For vertices $i \notin \mathcal{O}$, the vertex belongs to only one subgraph by definition of $\mathcal{O}$. Consequently, the corresponding variable $x_i^k$ appears in no consistency constraint and is independent of all other local copies. We may therefore simply rename this variable as $z_i$, without changing either the feasible region or the objective function. Thus, all local variables can be represented by a single variable $z_i$ associated with each vertex of the original graph, yielding
    \begin{equation}
    \begin{aligned}
        \max \quad & \sum_{k=1}^{K} \sum_{(i,j) \in E_k} w_{ij} ( z_i + z_j - 2z_i z_j) \\
        \text{s.t} \quad & 0 \le z_i \le 1 & \forall i \in \mathcal{O}
    \end{aligned}
    \end{equation}

    Finally, by construction of the edge partition~\eqref{partitioning}, every edge of the original graph belongs to exactly one set $E_k$.
    Therefore, the sum over the subgraph edge sets can be recombined into a sum over the original edge set:

    \begin{equation}
    \begin{aligned}
        \max \quad & \sum_{(i,j) \in E} w_{ij} ( z_i + z_j - 2z_i z_j) \\
        \text{s.t} \quad & 0 \le z_i \le 1 & \forall i \in \mathcal{O}
    \end{aligned}
    \end{equation}
    This is exactly the continuous relaxation of the original problem (\ref{maxcut}).
    %\Halmos
\end{proof}

\subsection{Column Generation for subgraphs decomposition}
\label{Sec:CG_for_Maxcut}
To solve problem (\ref{eq:quadratic_maxcut_intersect}) within a framework similar to the hybrid matrix generation of Sec.~\ref{Sec:Hybrid_Matrix_Generation}, we apply a Dantzig-Wolfe reformulation by expressing each feasible solution of subproblem $k$ as a convex combination of its extreme points. Let $\mathcal{P}_k$ denote the index set of the extreme points of the $k$-th subproblem.

Unlike in the matrix generation framework, where the generated solutions correspond to matrices, the solutions in this formulation are vectors representing feasible solutions of the subproblems. 
This procedure is known as column generation (CG), and the process remains the same.

The continuous relaxation of the resulting Dantzig-Wolfe reformulation of problem (\ref{eq:quadratic_maxcut_intersect}) can therefore be written as:
    \begin{equation}
    \begin{aligned}
        \max \quad & \sum_{k=1}^{K} \sum_{p \in \mathcal{P}_k} \lambda_{pk} \left( w_{ij} ( x_i^{kp} + x_j^{kp} - 2x_i^{kp} x_j^{kp}) \right)\\
        \text{s.t} \quad & \sum_{p \in \mathcal{P}_k} \lambda_{pk} x_i^{kp} = z_i & \forall k, \forall i \in \mathcal{O} \cap V_k \quad  & [\mu_{ik}]\\
        & \sum_{p \in P_k } \lambda_{pk} = 1 & \forall k \quad  & [\pi_k] \\
        & \lambda_{pk} \ge 0 & \forall k, \forall p \in P_k \\
        & 0 \le z_i \le  1 &  \forall i \in \mathcal{O}
    \end{aligned},    \label{eq:DWR_quadratic_maxcut_intersect}
    \end{equation}
    where $\lambda_{pk}$ are  the convex-combination weights for each subgraph $k$, and $\mu_{ik}$ and $\pi_k$ are the dual variables corresponding to the overlap constraints and convexity constraints respectively. 
    Given the master problem (\ref{eq:DWR_quadratic_maxcut_intersect}), a pricing problem is formulated for each subgraph $G_k$. Each pricing problem seeks a new cut in $G_k$ that can be added to the master problem to improve its solution. 
    The objective of the subproblem (\ref{pricing_quadratic_maxcut_intersect}) is to identify a cut  which may potentially improve the solution of the master problem. This solution will depend on the dual variables $\mu_{ik}$ (i.e., the vertex in the intersection).
    \begin{equation}
    \begin{aligned}
        \max \quad & \sum_{(i,j) \in E_k} w_{ij} \left( x_i^k + x_j^k -2x_i^k x_j^k \right) - \sum_{i \in \mathcal{O} \cap V_k} \mu_{ik} x_i^k - \pi_k \\
        \text{s.t} \quad & x_i^k \in \{0,1\} & \forall i \in V_k
    \end{aligned}  \label{pricing_quadratic_maxcut_intersect}
    \end{equation}
    The pricing problem (\ref{pricing_quadratic_maxcut_intersect}) is a Max Cut problem, %with modified weights, 
    where the weights of the edges are adjusted based on the dual variables $\mu_{ik}$ associated with the constraints in the master problem.

    This method decomposes the original problem into smaller subproblems with a controlled size, making them suitable for quantum or hybrid optimization frameworks. 
    Combined with the hybrid matrix generation (Fig.~\ref{fig:hybrid_matrix_generation}), this decomposition provides a framework that can address Max Cut instances of arbitrary size while keeping the individual optimization subproblems within a tractable size. 
    This column generation approach provides strong bounds, but we observed that its performance is highly dependent on the underlying decomposition.This observation is supported by experiments conducted on multiple decompositions of the same problem instances, two representative cases of which are presented in Sec.~\ref{Sec:MC_Result}. In particular, decompositions with fewer subgraphs and fewer overlapping nodes tend to provide better bounds and better computational performance.

\subsection{Experimental Results}
\label{Sec:MC_Result}
We present the results obtained with both the classical and hybrid column generation approaches (Sec.~\ref{Sec:CG_for_Maxcut}), based on the intersection formulation~\eqref{eq:quadratic_maxcut_intersect}. 
All the tests are performed in the same way as for the matrix generation approach (\ref{Sec:MG_result}) on Magi (\cite{magi_hpc_documentation}) and the code is also publicly available (\cite{Deshayes2026MaxCutCG}). We compare the bounds obtained from this approach with those obtained from the Gurobi's linear continuous and convex relaxations (\cite{gurobi_documentation}) of both the original formulation (\ref{maxcut}) and our new formulation with subgraph decomposition (\ref{eq:quadratic_maxcut_intersect}). We also compare these bounds with those obtained from Mosek semidefinite programming relaxation for the original problem (\ref{maxcut}), as well as with the optimal values of the Max Cut problem for each instance.
The computational experiments  are performed using Gurobi (\cite{gurobi_documentation}) on benchmark instances from the BiqMac library (\cite{biqmac_library}) and from the BiqBin benchmark repository (\cite{biqbin_benchmark_instances}). The different achieved bounds are reported in Tab.~\ref{tab:comparison_bound}, and the detailed statistics of the classical column generation with the QBI (\ref{eq:quadratic_maxcut_intersect}) formulation in Tab.~\ref{tab:cg_maxcut_statistique}.

    \begin{table}[h]
    \centering
    \scriptsize
    \begin{tabular}{l|c|c|c|c|c|c|c}
        \hline
        Instance & Column generation & QUBO cont. & QUBO Convex & QBI cont. & QBI Convex & SDP & Optimal \\
        \hline
        g05\_60.0 & \underline{671} & 885 & 769.7 & 885 & 744.48 & \textbf{550.05} & 536 \\
        g05\_80.0 & \underline{1163} & 1580 & 1388.83 & 1580 & 1306.35 & \textbf{950.92} & 929 \\
        g05\_100.0 & \underline{1841} & 2475 & 3080.48 & 2475 & 2039.75 & \textbf{1463.52} & 1430 \\
        \hline
        pm1d\_80.0 & \underline{758} & 1524 & 1409.69 & 1524 & 1077.61 & \textbf{269.97} & 227 \\
        pm1d\_100.0 & \underline{1188} & 2436 & 2969.68 & 2436 & 1598.49 & \textbf{405.39} & 340 \\
        \hline
        pm1s\_80.0 & \underline{116} & 154 & 146.72 & 154 & 158.63 & \textbf{90.29} & 79 \\
        pm1s\_100.0 & \underline{209} & 260 & 281.8 & 260 & 248.19 & \textbf{143.23} & 127 \\
        \hline
        pw01\_100.0 & 2425 & 2711 & \underline{2346.64} & 2711 & 2521.82 & \textbf{2125.42} & 2019 \\
        pw05\_100.0 & 10803 & 13801 & \underline{10182.92} & 13801 & 11664.25 & \textbf{8427.7} & 8190 \\
        pw09\_100.0 & 18232 & 24607 & \underline{15169.55} & 24607 & 19951.94 & \textbf{13805.96} & 13585 \\
        \hline
        w01\_100.0 & 1127 & 1264 & \underline{946.57} & 1264 & 1184.43 & \textbf{740.88} & 651 \\
        w05\_100.0 & 4333 & 6582 & \underline{3597.54} & 6582 & 5111.35 & \textbf{1918.04} & 1646 \\
        w09\_100.0 & 6510 & 11787 & \underline{4754.17} & 11787 & 8258.97 & \textbf{2500.3} & 2121 \\
        \hline
        G1 graph & \textbf{16565.0} & 19176.0 & 19007.89 & 19176.0 & 38352.0 & - & 11624 \\
        G2 graph & \textbf{16544.92} & 19176.0 & 19373.8 & 19176.0 & 38352.0 & - & 11620 \\
        G3 graph & \textbf{16496.0} & 19176.0 & 19249.52 & 19176.0 & 38352.0 & - & 11622 \\
        G4 graph & \textbf{16516.0} & 19176.0 & 19093.93 & 19176.0 & 38352.0 & - & 11646 \\
        G5 graph & \textbf{16566.0} & 19176.0 & 19219.63 & 19176.0 & 38352.0 & - & 11630\\
        G6 graph & \textbf{7862.0} & 9665.0 & 10105.34 & 9665.0 & 21457.0 & - & 2177 \\
        G7 graph & \textbf{7708.0} & 9513.0 & 10306.33 & 9513.0 & 21459.0 & - & 2006 \\
        G8 graph & \textbf{7686.0} & 9503.0 & 10199.54 & 9503.0 & 21354.0 & - & 2005 \\
        G9 graph & \textbf{7700.0} & 9556.0 & 10077.06 & 9556.0 & 21281.0 & - & 2051 \\
        \hline
    \end{tabular}
    \caption{Comparison of relaxation bounds. The ``Column generation'' column shows the bound obtained from the column generation approach with the formulation with intersection (\ref{eq:quadratic_maxcut_intersect}), while the ``QUBO cont.'' and ``QUBO Convex'' columns show the bounds obtained from the continuous and convex relaxations of the QUBO formulation (\ref{maxcut}), respectively. The ``QBI cont.'' and ``QBI Convex'' columns show the bounds obtained from the continuous and convex relaxations of the QBI formulation  (\ref{eq:quadratic_maxcut_intersect}), respectively. The ``SDP'' column shows the bound obtained from a Mosek (\cite{Mosek}) semidefinite programming relaxation for the QUBO formulation (\ref{maxcut}), and the ``Optimal'' column shows the optimal value of the Max Cut problem for each instance.}
    \label{tab:comparison_bound}
    \end{table}

    \begin{table}[h]
    \centering
    \scriptsize
    \begin{tabular}{l|c|c|c|c|c|c}
        \hline
        Instance & Density & \# Pricing & Time (s) & \# Subgraphs & Max size & Max usage \\
        \hline
        g05\_60.0 & 0.25 & 1743 & 10.41 & 25 & 15 & 10 \\
        g05\_80.0 & 0.25 & 3492 & 42.55 & 42 & 15 & 11 \\
        g05\_100.0 & 0.25 & 5163 & 64.42 & 67 & 15 & 15 \\
        \hline
        pm1d\_80.0 & 0.5 & 4685 & 72.81 & 65 & 15 & 18 \\
        pm1d\_100.0 & 0.5 & 8154 & 153.82 & 97 & 15 & 20 \\
        \hline
        pm1s\_80.0 & 0.05 & 1002 & 3.47 & 16 & 15 & 6 \\
        pm1s\_100.0 & 0.05 & 1704 & 5.89 & 26 & 15 & 9 \\
        \hline
        pw01\_100.0 & 0.05 & 1889 & 6.17 & 25 & 15 & 9\\
        pw05\_100.0 & 0.25 & 5773 & 51.13 & 68 & 15 & 15 \\
        pw09\_100.0 & 0.45 & 8088 & 161.28 & 93 & 15 & 19 \\
        \hline
        w01\_100.0 & 0.05 & 1774 & 4.37 & 28 & 15 & 8 \\
        w05\_100.0 & 0.25 & 5699 & 41.37 & 69 & 15 & 15 \\
        w09\_100.0 & 0.45 & 5078 & 62.46 & 90 & 15 & 20 \\
        \hline
        G1 graph & 0.03 & 59737 & 3796.55 & 1048 & 15 & 40 \\
        G2 graph & 0.03 & 63003 & 5929.54 & 1045 & 15 & 41 \\
        G3 graph & 0.03 & 62581 & 5412.5 & 1042 & 15 & 37 \\
        G4 graph & 0.03 & 60413 & 3910.76 & 1043 & 15 & 46 \\
        G5 graph & 0.03 & 59136 & 3172.42 & 1048 & 15 & 41 \\
        G6 graph & 0.03 & 48204 & 754.43 & 1048 & 15 & 40 \\
        G7 graph & 0.03 & 46961 & 577.59 & 1045 & 15 & 41 \\
        G8 graph & 0.03 & 45975 & 568.69 & 1042 & 15 & 37 \\
        G9 graph & 0.03 & 46992 & 667.29 & 1043 & 15 & 46 \\
        \hline
    \end{tabular}
    \caption{Column generation with the formulation with intersection (\ref{eq:quadratic_maxcut_intersect}) statistics. ``\# Pricing'' is the number of pricing problems solved. ``Time (s)'' corresponds to the total duration of the column generation procedure, ``\# Subgraphs'' to the number of subgraphs identified during decomposition while ``Max size'' is a parameter used to limit the size of each subgraph, and ``Max usage'' corresponds to the maximum number of occurrences of a node in different subgraphs.}
    \label{tab:cg_maxcut_statistique}
    \end{table}

    We can observe that the column generation approach with the formulation with intersection (\ref{eq:quadratic_maxcut_intersect}) provides better bounds than the continuous relaxation of the QUBO formulation (\ref{maxcut}) and, by Prop.~\ref{egalite_relaxation}, also for continuous relaxation of the QBI (\ref{eq:quadratic_maxcut_intersect}) formulation for all instances, and better bounds than the convex relaxation of the QUBO formulation for most instances. 
    It also provides better bounds than the convex relaxation of the QBI formulation (\ref{eq:quadratic_maxcut_intersect}) for all instances. 
    However, the Mosek semidefinite programming relaxation provides better bounds than the column generation approach for all instances, as expected from a stronger relaxation. Nevertheless, the SDP relaxation faces scalability issues on larger instances and cannot be solved within the available memory limit of 32 GB of RAM, whereas our approach is able to handle such instances.

    Then, we introduced the proposed hybridization (Fig.~\ref{fig:hybrid_matrix_generation}) in the matrix generation and tested it on several instances many times. 
    The choice of quantum algorithms differs from that of the previous computational section. There, we investigated QA and QAOA. In the present experiments, we consider QA (still with the D-wave quantum annealing simulator (\cite{dwave_dimod_documentation} and Grover Adaptive Search (GAS) implemented with Qiskit library (\cite{qiskit2024}), while QAOA is no longer considered. This choice is motivated by our previous results in Sec.~\ref{Sec:MG_result}, which showed that QAOA provided unsatisfactory results while requiring substantial computational time. We therefore chose to investigate alternative approaches. Conversely, GAS had not been considered in the previous experiments because the pricing problems were too large to be efficiently simulated with this algorithm. We now include GAS in the evaluation of the proposed column generation framework in Sec.~\ref{Sec:CG_for_Maxcut}.
    
    For quantum algorithms, we perform 10 or 20 iterations, depending on the algorithm (that is, we run them multiple times and take a measurement each time). Thus, if the solution is different from the previous one but remains positive, we keep it and add it to the RMP. The number of runs is deliberately kept limited to control the computational cost of the experiments.
        
    \begin{table}[h!]
    \centering
    \scriptsize
    \begin{tabular}{l|c|c|c}
        \hline
        Instance & Quantum calls & Classical calls & \# Subgraphs \\
        \hline
        g05\_60.0  & 1957 & 25.1 & 25  \\
        g05\_80.0  & 3251.5 & 42.1 & 42 \\
        g05\_100.0  & 5329 & 67 & 67  \\
        \hline
        pm1d\_80.0  & 5474.7 & 65 & 65  \\
        pm1d\_100.0  & 8064.4 & 97 & 97  \\
        \hline
        pm1s\_80.0  & 901.2 & 16 & 16 \\
        pm1s\_100.0 & 1740 & 26 & 26  \\
        \hline
        pw01\_100.0  & 1805 & 25 & 25 \\
        pw05\_100.0  & 6242.1 & 68 & 68  \\
        pw09\_100.0  & 7852.3 & 93.3 & 93  \\
        \hline
        w01\_100.0  & 1842.4 & 28 & 28 \\
        w05\_100.0  & 5616.8 & 69 & 69  \\
        w09\_100.0  & 6801.5 & 90.1 & 90  \\
        \hline
        G1 graph  & 63591.36 & 1057.45 & 1048 \\
        G2 graph  & 63152.36 & 1051.72 & 1045 \\
        G3 graph  & 63009.9 & 1049.18 & 1042 \\
        G4 graph  & 63242.54 & 1050.36 & 1043 \\
        G5 graph  & 63121.29 & 1055.59 & 1048 \\
        G6 graph  & 58649.9 & 1053.91 & 1048 \\
        G7 graph  & 57354.67 & 1050.58 & 1045 \\
        G8 graph  & 57699.92 & 1047 & 1042 \\
        G9 graph  & 58765.58 & 1048 & 1043 \\
        \hline
    \end{tabular}
    \caption{Hybrid column generation analysis for the Max Cut decomposition (\ref{eq:DWR_quadratic_maxcut_intersect}) with quantum annealing simulation to solve the pricing problem. The “Quantum calls” and “Classical calls” columns indicate the number of subgraphs processed by the quantum solver or the classical solver, respectively. “\# Subgraphs” corresponds to the number of subgraphs identified for the decomposition formulation. The maximum size of each subgraph is 15, and the number of iterations is 20.}
    \label{tab:hybrid_maxcut_QA}
    \end{table}

    \begin{table}[h!]
    \centering
    \scriptsize
    \begin{tabular}{l|c|c|c|c|c}
        \hline
        Instance & CG Value & Quantum calls & Classical calls & \# Subgraphs  & \# Pricing\\
        \hline
        g05\_60.0  & 676 & 1004.2 & 292 & 46  & 1451 \\
        g05\_80.0  & 1191 & 1748.2 & 492.6 & 83 & 2684 \\
        g05\_100.0  & 1864 & 2772.4 & 788.6 & 128 & 4015 \\
        \hline
        pm1d\_80.0  & 848 & 2891.6 & 901.6 & 124 & 2421\\
        pm1d\_100.0  & 1340 & 4569 & 1382.5 & 196 & 3644 \\
        \hline
        pm1s\_80.0  & 134 & 474.6 & 115 & 29 & 857 \\
        pm1s\_100.0 & 216 & 727.8 & 167.4 & 43 & 1288 \\
        \hline
        pw01\_100.0  & 2472 & 1238.4 & 568 & 43 & 1369 \\
        pw05\_100.0  & 11027 & 4830.4 & 2235.4 & 132 & 3713\\
        pw09\_100.0  & 18556 & 7004.2 & 3330.5 & 179 & 4504\\
        \hline
        w01\_100.0  & 1142 & 1296.6 & 512.2 & 45 & 1253 \\
        w05\_100.0  & 4659 & 4699 & 1967 & 132 & 3034\\
        w09\_100.0  & 7446.0 & 6827.0 & 2870.0 & 180 & 3372 \\
        \hline
    \end{tabular}
    \caption{Hybrid column generation analysis for the Max Cut decomposition (\ref{eq:DWR_quadratic_maxcut_intersect}) with Grover Adaptive Search simulation to solve the pricing problem. The “Quantum calls” and “Classical calls” columns indicate the number of pricing problems solved using quantum methods or a classical solver for all subgraphs. The ``CG Value'' corresponds to the value obtained at the end of the process. “\# Subgraphs” corresponds to the number of subgraphs identified for the decomposition formulation. As for “\# Pricing,” this is the number of pricing problems solved using this decomposition in the classical column generation (classical solver used as the pricing solver). The maximum size of each subgraph is 10. The number of iterations is 10.}
    \label{tab:hybrid_maxcut_GAS}
    \end{table}

    The exposed results for the hybridization with QA and GAS of the column generation in Tab.~\ref{tab:hybrid_maxcut_QA} and Tab.~\ref{tab:hybrid_maxcut_GAS} respectively demonstrates the effectiveness of the proposed method. Indeed, the number of pricings solved by %classical solver like 
    Gurobi %(\cite{gurobi_documentation}) 
    (which is expected to be slower than quantum one) is extremely low for all instances when we use quantum annealing as pricing solver. In fact, this number is very close to the theoretical minimum number of standard calls required to ensure that the hybrid matrix is generated optimally—namely, one call per subgraph.
    When GAS is used as a solver for the pricing problem, the results differ slightly from this optimal number of conventional iterations, but still make it possible to significantly reduce the number of conventional iterations.
    Note that Tab.~\ref{tab:hybrid_maxcut_GAS} does not include the “graph” instances (\cite{biqbin_benchmark_instances}), as their larger size would result in prohibitively long classical simulation times for GAS.

    Given the strong bounds provided by the SDP relaxation, we also tested the quantum approaches proposed in \cite{henstra_multiplicative} and \cite{brandao2017}. However, applying these methods to our decomposition proved challenging. The large number of consistency constraints induced by overlapping subgraphs creates strong coupling between the local SDP problems, preventing them from being treated independently and significantly affecting the convergence of the hybrid approaches. This highlights a trade-off in the decomposition: smaller subproblems are more suitable for quantum processing, but may require more consistency constraints between them.

\section{Conclusion}

In this work, we investigated the integration of quantum algorithms within an exact optimization framework. By using quantum algorithms to solve the pricing problems arising in matrix generation, the proposed approach can exploit quantum computing as a subroutine while retaining the exactness of the overall classical optimization procedure. In particular, the quantum component is used to generate improving columns, while the classical matrix-generation framework controls the optimization process and certifies optimality. We are able to reduce the number of pricing subproblems solved by classical solver by $23\%$ on average  when quantum annealing is used.
The resulting framework can, in principle, be applied to binary quadratic optimization problems with quadratic constraints, but its practical applicability is currently limited by the size of the pricing problems that can be handled by available quantum hardware.

To address this limitation, we proposed a graph-based decomposition for the Max Cut problem that divides a large instance into smaller subproblems suitable for quantum processing. These subproblems are incorporated into the hybrid matrix generation framework, allowing the pricing computation to be distributed across several smaller instances rather than requiring a single quantum device to handle the complete problem.

The computational results show that the proposed decomposition not only alleviates the hardware-size limitation, but can also improve the behavior of the hybrid matrix-generation method on QUBO instances. It allows to reduce by almost $100\%$ the number of standard calls used for pricing resolution. This suggests that problem-specific decompositions can play an important role in making quantum-assisted optimization methods more compatible with current quantum hardware.

Future work will focus on extending the decomposition approach to other classes of binary quadratic optimization problems, particularly constrained one. We also plan to develop a framework to solve the subproblem of the matrix generation (\ref{eq:pricing}), which is a QUBO (i.e. can be written as a Max Cut problem), with the proposed approach in Sec.~\ref{Sec:Max-Cut_Decomposition} by adding a branching framework.

\printbibliography[title={References}]

\end{document}